\documentclass[10pt, letterpaper, twoside, twocolumn]{IEEEtran}

\usepackage{ifpdf}
\usepackage{balance} % For balanced columns on the last page

\usepackage{color, soul}
\usepackage{colortbl}
\usepackage[dvipsnames]{xcolor}
\usepackage{url}
\usepackage[colorlinks=true,linkcolor=blue,urlcolor=blue,urlcolor=blue,citecolor=blue]{hyperref}
\usepackage{booktabs} % For formal tables
\usepackage{cite}
\usepackage{graphicx}
\usepackage[export]{adjustbox}
\usepackage[subrefformat=parens, labelformat=parens]{subfig}
\usepackage[font=footnotesize, labelfont=footnotesize]{caption}
\usepackage{caption}
\usepackage{amsmath,amssymb,amsfonts}
\usepackage{multirow,makecell}

\usepackage{footnote}
\makesavenoteenv{tabular}
\makesavenoteenv{table}
\usepackage{tablefootnote}
\usepackage{tabularray}
\usepackage{threeparttable}

\usepackage{algorithm, algorithmicx, algpseudocode}
\usepackage{bm, bbold, upgreek}
\usepackage{tabularx}
\newcolumntype{K}[1]{>{\centering\arraybackslash}p{#1}}
\usepackage{enumitem}

\usepackage{todonotes}

\usepackage{makecell}

\begin{document}

%% COMMENTS
\definecolor{lightgray}{gray}{0.9}
\definecolor{lightblue}{rgb}{0.9,0.9,1}
\definecolor{LightMagenta}{rgb}{1,0.5,1}
\definecolor{red}{rgb}{1,0,0}
\definecolor{brightgreen}{rgb}{0.4, 1.0, 0.0}

\newcommand\couldremove[1]{{\color{lightgray} #1}}
\newcommand{\remove}[1]{}
\newcommand{\move}[2]{ {\textcolor{Purple}{ \bf --- MOVE #1: --- }} {\textcolor{Orchid}{#2}} }

%% FOR COMMENTS & EDITS
\newcommand{\hlc}[2][yellow]{ {\sethlcolor{#1} \hl{#2}} }
\newcommand\note[1]{\hlc[SkyBlue]{-- #1 --}} % highlighted notes of other colors.
% For colors info from xcolor package, check out:
% http://en.wikibooks.org/wiki/LaTeX/Colors

\newcommand\mynote[1]{\hlc[yellow]{#1}}
\newcommand\tingjun[1]{\hlc[yellow]{TC: #1}}
\newcommand\zhihui[1]{\hlc[LightMagenta]{ZG: #1}}
\newcommand\tom[1]{\hlc[brightgreen]{TOM: #1}}
\newcommand\andy[1]{\hlc[pink]{Andy: #1}}
\newcommand\bill[1]{\hlc[cyan!50]{Bill: #1}}
\newcommand\change[1]{{\color{blue} {#1}}}

% Revision highlights
\newcommand{\TODO}[1]{\textcolor{red}{#1}}
\newcommand{\revise}[1]{\textcolor{blue}{#1}}

% \newcommand\mynote[1]{\hlc[yellow]{#1}}
% \newcommand\tingjun[1]{\hlc[yellow]{TC: #1}}
% \newcommand\zhihui[1]{\hlc[LightMagenta]{ZG: #1}}
% \newcommand\tom[1]{\hlc[brightgreen]{TOM: #1}}
% % \newcommand\xiao[1]{\hlc[yellow]{XZ: #1}}
% \newcommand\change[1]{{\color{blue} {#1}}}

\newcommand{\myparatight}[1]{\vspace{0.5ex}\noindent\textbf{#1~~}}

\newcommand{\cmark}{\ding{51}}%
\newcommand{\xmark}{\ding{55}}%
\newcommand{\greencheck}{\color[HTML]{3C8031}{\cmark}}
\newcommand{\redcross}{\color[HTML]{ED1B23}{\xmark}}
\newcommand{\greenno}{\color[HTML]{3C8031}{\textbf{No}}}
\newcommand{\redyes}{\color[HTML]{ED1B23}{\textbf{Yes}}}
\newcommand{\greenlow}{\color[HTML]{3C8031}{\textbf{Low}}}
\newcommand{\redhigh}{\color[HTML]{ED1B23}{\textbf{High}}}

\newcommand*\circledwhite[1]{\tikz[baseline=(char.base)]{
            \node[shape=circle,draw,inner sep=0.6pt] (char) {\scriptsize{#1}};}}

\newcommand*\circled[1]{\tikz[baseline=(char.base)]{
            \node[shape=circle,draw,fill=black,text=white,inner sep=1pt] (char) {\scriptsize{#1}};}}

%% paper-specific variable/notation
\newcommand{\name}{{SS-CGA}}
\newcommand{\namebf}{{\textbf{SS-CGA}}}

\newcommand{\agora}{Agora}
\newcommand{\agorabf}{\textbf{Agora}}

\newcommand{\armavec}{\sf Savannah-mc (arma-vec)}
\newcommand{\armacube}{\sf Savannah-mc (arma-cube)}

%%This is a special cell that allows using \\ inside the cell to add a new line
\newcommand{\specialcell}[2][c]{%
  \begin{tabular}[#1]{@{}c@{}}#2\end{tabular}}

\newcommand{\iu}{{j}}

\newcommand{\littlesum}{\mathop{\textstyle\sum}}
\newcommand{\littleint}{\mathop{\textstyle\int}}

% config
\newcommand{\siso}{SISO}
\newcommand{\mimoTwoByTwo}{2$\times$2}
\newcommand{\mimoFourByFour}{4$\times$4}

% lib
\newcommand{\bbdev}{\textsf{bbdev}}

% PHY
\newcommand{\scs}{{\Delta f}}
\newcommand{\scNum}{N_{\textrm{sc}}}
\newcommand{\sampRate}{F_{\textrm{s}}}
\newcommand{\fftSize}{N_{\textrm{FFT}}}
\newcommand{\chMat}{{\textbf{H}}}
\newcommand{\chVec}{{\textbf{h}}}
\newcommand{\precodeMat}{{\textbf{P}}}
\newcommand{\numSymPerFrm}{N_{\textrm{symbol}}}
\newcommand{\symDuration}{T_{\textrm{symbol}}}

% units
\newcommand{\usec}{$\mu$s} % us or usec
\newcommand{\msec}{ms}     % ms or msec

% DSP stages
\newcommand{\fft}{\textsf{fft}}
\newcommand{\ifft}{\textsf{ifft}}
\newcommand{\csi}{\textsf{csi}}
\newcommand{\precode}{\textsf{precode}}
\newcommand{\encode}{\textsf{enc}}
\newcommand{\decode}{\textsf{dec}}
\newcommand{\modul}{\textsf{modul}}
\newcommand{\demod}{\textsf{demod}}
\newcommand{\equal}{\textsf{equal}}

% LDPC parameters
\newcommand{\tbSize}{T}
\newcommand{\tbCrcSize}{T_{\textrm{crc}}}
\newcommand{\cbSize}{K_{\textrm{cb}}}
\newcommand{\cbNum}{N_{\textrm{cb}}}
\newcommand{\liftingSize}{Z_{c}}
\newcommand{\liftingSizeSet}{\mathbf{\Theta}}
\newcommand{\fillerBitNum}{N_{\textrm{filler}}}

\newcommand{\codeRate}{R}

\newcommand{\throughput}{Tp}
\newcommand{\codingTime}{t}
\newcommand{\informationBits}{K'}

% Thresholds
\newcommand{\thresPower}{\theta_{\textrm{Power}}}
\newcommand{\thresOtsu}{\theta_{\textrm{Otsu}}}
\newcommand{\thresPSD}{\theta_{\textrm{PSD}}}
\newcommand{\thresIoU}{\theta_{\textrm{IoU}}}

% Real-time parameters
\newcommand{\tput}{\lambda} % throughput
\newcommand{\lat}{l} % latency

% MO parameters
\newcommand{\se}{E}

% OTFS parameters
\newcommand{\numDelayBin}{M}
\newcommand{\numDopplerBin}{N}
\newcommand{\delay}{\tau}
\newcommand{\DopplerShift}{\nu}
\newcommand{\delayRes}{\Delta\delay} % delay resolution
\newcommand{\DopplerRes}{\Delta\DopplerShift} % Doppler resolution
\newcommand{\freqSpacing}{\Delta f} % equivalent to OFDM subcarrier spacing, = Doppler period
\newcommand{\pathIdx}{i}
\newcommand{\pathDelay}{\tau_{\pathIdx}}
\newcommand{\pathDoppler}{\nu_{\pathIdx}}
\newcommand{\pathGain}{h_{\pathIdx}}
\newcommand{\delayIdx}{k}
\newcommand{\DopplerIdx}{l}
\newcommand{\pilotDelayIdx}{K_0}
\newcommand{\pilotDopplerIdx}{L_0}
\newcommand{\pathDelayIdx}{{\delayIdx}_{\pathIdx}}
\newcommand{\pathDopplerIdx}{{\DopplerIdx}_{\pathIdx}}

\newcommand{\delayPeriod}{\tau_{p}}
\newcommand{\DopplerPeriod}{\nu_{p}}

\newcommand{\chEleDD}{H_{\textrm{dd}}}
\newcommand{\chMatDD}{\textbf{H}_{\textrm{dd}}}
\newcommand{\chEleDDEst}{\widehat{H}_{\textrm{dd}}}
\newcommand{\chMatDDEst}{\widehat{\textbf{H}}_{\textrm{dd}}}
\newcommand{\chMatDDEstHerm}{\widehat{\textbf{H}}^\textrm{H}_{\textrm{dd}}}

% OTFS data structure parameters
\newcommand{\chMatDDRowIdx}{q}
\newcommand{\chMatDDColIdx}{r}
\newcommand{\chMatDDColIdxMapped}[1]{{\chMatDDColIdx}_{\pathIdx}(#1)}
\newcommand{\chMatDDColIdxMappedRowIdx}{\chMatDDColIdxMapped{\chMatDDRowIdx}}
\newcommand{\chMatDDRowIdxMapped}[1]{{\chMatDDRowIdx}_{\pathIdx}(#1)}
\newcommand{\chMatDDRowIdxMappedColIdx}{\chMatDDRowIdxMapped{\chMatDDColIdx}}
\newcommand{\sparseCoe}{D}
\newcommand{\mvmCoe}[2]{\sparseCoe_{{#1},{#2}}}
\newcommand{\coePathRowIdx}{\mvmCoe{\pathIdx}{\chMatDDRowIdx}}
\newcommand{\chMatDDColDelayBinOffset}{{d}_{\delayIdx}(\pathIdx)}
\newcommand{\chMatDDColDopplerBinOffset}{{d}_{\DopplerIdx}(\pathIdx)}
\newcommand{\chMatDDRowDelayBinOffset}{{\delta}_{\delayIdx}(\pathIdx)}
\newcommand{\chMatDDRowDopplerBinOffset}{{\delta}_{\DopplerIdx}(\pathIdx)}
\newcommand{\chPathGain}{h_{\pathIdx}}
\newcommand{\phCompFactor}{\gamma_{\pathIdx,{\chMatDDRowIdx}}}
\newcommand{\phTwisted}{\phi_{\pathIdx,{\chMatDDRowIdx}}}
\newcommand{\rawDelayOffset}{A_{\pathIdx,{\chMatDDRowIdx}}}
\newcommand{\DelayOffsetWrapCnt}{n_{\pathIdx,{\chMatDDRowIdx}}}

\newcommand{\chNoiseDDVec}{\textbf{w}_{\textrm{dd}}}
\newcommand{\chNoiseDDMat}{\textbf{W}_{\textrm{dd}}}
\newcommand{\chNoiseDDMatEle}{W_{\textrm{dd}}}
\newcommand{\chNoiseTD}{w}

\newcommand{\chEleMMSE}{H_{\textrm{LMMSE}}}
\newcommand{\chMatMMSE}{\textbf{H}_{\textrm{LMMSE}}}

\newcommand{\chResponse}{h_{\textrm{eff}}}

\newcommand{\chEffEstMat}{\hat{\mathbf{h}}_{\textrm{eff}}}
\newcommand{\chEffEstMatEle}{\hat{h}_{\textrm{eff}}}
\newcommand{\chEffMat}{\mathbf{h}_{\textrm{eff}}}
\newcommand{\chEffMatEle}{h_{\textrm{eff}}}

\newcommand{\sigTxDD}{X_{\textrm{dd}}}
\newcommand{\sigTxDDVec}{\mathbf{x}_{\textrm{dd}}}
\newcommand{\sigTxDDVecEle}{x_{\textrm{dd}}}
\newcommand{\sigTxDDVecEst}{\widehat{\mathbf{x}}_{\textrm{dd}}}
\newcommand{\sigTxDDVecEstDemodEle}{\breve{x}_{\textrm{dd}}}
\newcommand{\sigTxDDMatEle}{X_{\textrm{dd}}}
\newcommand{\sigTxDDMat}{\mathbf{X}_{\textrm{dd}}}
\newcommand{\sigTxDDMatEst}{\widehat{\mathbf{X}}_{\textrm{dd}}}

\newcommand{\sigTxTdVecEle}{x}
\newcommand{\sigTxTdVec}{\mathbf{x}}
\newcommand{\sigTxTdMatEle}{X}
\newcommand{\sigTxTdMat}{\mathbf{X}}

\newcommand{\sigRxDD}{Y_{\textrm{dd}}}
\newcommand{\sigRxDDVec}{\mathbf{y}_{\textrm{dd}}}
\newcommand{\sigRxDDMatEle}{Y_{\textrm{dd}}}
\newcommand{\sigRxDDMat}{\mathbf{Y}_{\textrm{dd}}}
\newcommand{\sigRxTd}{y}
\newcommand{\sigRxTdVec}{\mathbf{y}}
\newcommand{\sigRxTdMat}{\mathbf{Y}}

\newcommand{\chMaxDopplerFreq}{\nu_{\max}}

\newcommand{\bandwidth}{B}
\newcommand{\frameTime}{T_{\mathrm{frame}}}
\newcommand{\numPath}{P} % corresponds to the number of non-zero entries in the channel matrix

\newcommand{\heffThres}{\theta}
\newcommand{\chPathThresSet}{\widehat{\Omega}}

% OTFS CGA parameters
\newcommand{\noiseCovMat}{\mathbf{R}_{n}}
\newcommand{\cgaIter}{\xi}
\newcommand{\cgaIters}{\Xi}
\newcommand{\sqResNorm}{c_\textrm{norm}}

% OTFS exponential terms
\newcommand{\kernelFftMatEle}{E_{\text{Zak}}}
\newcommand{\kernelFftMat}{\mathbf{E}_{\text{Zak}}}
\newcommand{\twistMatEle}{E_{\text{twist}}}
\newcommand{\twistMat}{\mathbf{E}_{\text{twist}}}

% OTFS indexing
\newcommand{\delayIdxSet}{\mathcal{\numDelayBin}}
\newcommand{\DopplerIdxSet}{\mathcal{\numDopplerBin}}
\newcommand{\pathIdxSet}{\mathcal{\numPath}}
\newcommand{\gridFlatIdxSet}{\mathcal{Q}} % index set for flattened grid (0, 1, ..., mn-1)

% Other helpful
\newcommand{\jimg}{j}
\newcommand{\defn}{\triangleq}
\newcommand{\mymod}[2]{\langle #1 \rangle_{#2}}

% MIMO params
\newcommand{\numTxAnt}{n_t}
\newcommand{\numRxAnt}{n_r}

\newcommand{\myAbs}[1]{\left|{#1}\right|}
\newcommand{\myAng}[1]{\angle{#1}}
\newcommand{\myConjugate}[1]{{#1}^{*}}
\newcommand{\myTranspose}[1]{{#1}^{\top}}
\newcommand{\myHermitian}[1]{{#1}^{H}}
\newcommand{\myIsFunc}[1]{\mathbf{1}\{#1\}}

% Angle
\newcommand{\AoD}{\phi}
\newcommand{\AoDVec}{\bm{\upphi}}
\newcommand{\AoDbf}{\boldsymbol\phi}
\newcommand{\AoDDirectional}{\Phi}
\newcommand{\az}{\phi}
\newcommand{\azVec}{\bm{\upphi}}
\newcommand{\azVecUE}{\bm{\upphi}_{\textrm{UE}}}
\newcommand{\azbf}{\boldsymbol\phi}
\newcommand{\el}{\psi}
\newcommand{\elbf}{\boldsymbol\psi}

% Element Setup
\newcommand{\ElemComp}{w}
\newcommand{\ElemCompbf}{\mathbf{w}}
\newcommand{\ElemCompNew}{w^\prime}
\newcommand{\ElemCompNewbf}{\mathbf{w}^\prime}
\newcommand{\ElemAmp}{A}
\newcommand{\ElemAmpbf}{\mathbf{A}}
\newcommand{\ElemPhase}{\theta}
\newcommand{\ElemPhasebf}{\boldsymbol\theta}
\newcommand{\steer}{s}
\newcommand{\steerVec}{\mathbf{s}}
\newcommand{\steermat}{\mathbf{S}}
\newcommand{\beamPattern}{BP}

\newcommand{\bw}{B}
\newcommand{\carrierFreq}{f_{c}}
\newcommand{\carrierWave}{\lambda}

\newcommand{\csiMat}{\mathbf{H}}

\newcommand{\ASA}[2]{\textrm{ASA}({#1},{#2})}
\newcommand{\antNum}{N}
\newcommand{\antIdx}{n}
\newcommand{\antDist}{d}
\newcommand{\subarrayNum}{M}
\newcommand{\subarraySet}{\mathcal{M}}
\newcommand{\subarrayIdx}{m}
\newcommand{\subarrayAntNum}{N_{s}}
\newcommand{\subarrayAntIdx}{n}
\newcommand{\subarrayAntDist}{d}

\newcommand{\setSubarray}{\mathcal{A}}
\newcommand{\subarrayAlloc}{a}
\newcommand{\subarrayAllocVec}{\mathbf{a}}
\newcommand{\subarrayAllocMat}{\mathbf{A}}
\newcommand{\subarrayAllocSet}{\mathbb{A}}

% beamforming
\newcommand{\bfWeight}{w}
\newcommand{\bfWeightVec}{\mathbf{w}}
\newcommand{\bfAmp}{A}
\newcommand{\bfAmpVec}{\mathbf{A}}
\newcommand{\bfPhase}{\theta}
\newcommand{\bfPhaseVec}{\boldsymbol{\theta}}
\newcommand{\bfGain}{g}
\newcommand{\bfGainSig}[1]{g^{\textrm{sig}}_{#1}}
\newcommand{\bfGainInt}[2]{g^{\textrm{int}}_{{#1}\rightarrow{#2}}}

\newcommand{\power}{\mathcal{P}}
\newcommand{\powerSignal}{\mathcal{S}}
\newcommand{\powerSignalDiff}{d\mathcal{S}}
\newcommand{\powerInterf}{\mathcal{I}}
\newcommand{\powerInterfDiff}{d\mathcal{I}}
\newcommand{\powerNoise}{N}

% network model
\newcommand{\userNum}{U}
\newcommand{\userIdx}{u}
\newcommand{\userSet}{\mathcal{U}}

\newcommand{\userNumSub}{K}

\newcommand{\userSelected}{k}
\newcommand{\userSelectedNum}{K}
\newcommand{\userSelectedSet}{\mathcal{K}}

\newcommand{\userAngle}{\phi}
\newcommand{\userWeight}{\alpha}

\newcommand{\baseSNR}{\gamma}
\newcommand{\SNR}{\mathsf{SNR}}
\newcommand{\SNRMax}{\mathsf{SNR}^{\textrm{max}}}
\newcommand{\SINR}{\mathsf{SINR}}
\newcommand{\SINRMax}{\mathsf{SINR}^{\textrm{max}}}
\newcommand{\Capacity}{T}
\newcommand{\Rate}{R}
\newcommand{\RateMax}{\Rate^{\textrm{max}}}
\newcommand{\RateAvg}{\widebar{\Rate}}
\newcommand{\CapacityMax}{\Tilde{T}}
\newcommand{\suppress}{\alpha}

% Proportional Fair
\newcommand{\RateHist}{\widebar{\Rate}}

\newcommand{\past}{p}
\newcommand{\decay}{\beta}

\newcommand{\RateMean}{\Bar{R}}
\newcommand{\JFI}{\mathsf{JFI}}

%% Bold rows in a table
\newcolumntype{+}{>{\global\let\currentrowstyle\relax}}
\newcolumntype{^}{>{\currentrowstyle}}
\newcommand{\rowstyle}[1]{%
  \gdef\currentrowstyle{#1}%
  #1\ignorespaces
}

% Matrix representation
\newenvironment{spmatrix}[1]
 {\def\mysubscript{#1}\mathop\bgroup\begin{bmatrix}}
 {\end{bmatrix}\egroup_{\textstyle\mathstrut\mysubscript}}

\newcommand{\bigO}{\mathcal{O}} % Open at top left
\newcommand{\conv}{\ast}

\sloppy

\title{Marrying Delay--Doppler Waveforms and Parallel Computing: Zak-OTFS on GPUs}

\author{
{Chung-Hsuan Tung, Junyao Zheng, Shachar Kons, Anton Monk, Robert Calderbank, Tingjun Chen}
\thanks{This work was supported in part by NSF under grants CNS-2211944, CCF-2342690, ECCS-2434131, CNS-2443137, CNS-2450567, and OAC-2503010, AFOSR under grants FA 8750-20-2-0504 and FA 9550-23-1-0249, ARO under Awards No.~W911NF-26-2-A158 and W911NF-26-2-A165, and NVIDIA Academic Grants. C.-H.~Tung, J.~Zheng, R.~Calderbank, and T.~Chen are with the Department of Electrical and Computer Engineering, Duke University, Durham, NC 27708, USA (e-mail: \{chunghsuan.tung, junyao.zheng, robert.calderbank, tingjun.chen\}@duke.edu). S.~Kons and A.~Monk are with Cohere Technologies, San Jose, CA 95131, USA (e-mail: \{shachar.kons, anton.monk\}@cohere-tech.com).}
\vspace{-5mm}
}

%% maketitle
\maketitle

\setlength{\abovedisplayskip}{6pt}
\setlength{\belowdisplayskip}{6pt}

\begin{abstract}
Orthogonal time frequency space (OTFS) modulation has attracted significant interest as a waveform candidate for high-mobility wireless communications, owing to its ability to exploit the delay-Doppler channel structure for robust signal detection.
As next-generation systems push toward virtualized radio access networks (vRAN) with stringent real-time processing constraints, the computational feasibility of OTFS receiver processing becomes as critical as its spectral performance.
In this article, we examine the OTFS receiver pipeline from a computational perspective and compare it with conventional orthogonal frequency-division multiplexing (OFDM) under aligned time–frequency resources.
We show that waveform structure fundamentally governs computation pattern: OFDM enables decoupled, symbol-level processing with low arithmetic intensity, while OTFS induces coupled, frame-level computation with high arithmetic intensity and inherent batching.
Through complexity analysis and benchmarking across CPU and GPU platforms, we map waveform-induced computation patterns to hardware affinity and offer concrete guidelines for implementing real-time OTFS baseband processing in vRAN deployments.
\end{abstract}


%%
%% table begins
\begin{table*}[!t]
\centering
\caption{Waveform Characteristics and Time--Frequency Occupancy for OFDM and Zak-OTFS.}
\label{tab:ofdm_vs_otfs}
\renewcommand{\arraystretch}{1.15}
\begin{tabular}{|c|c|c|}
\hline
& \textbf{OFDM}
& \textbf{Zak-OTFS}
\\

\hline
Modulation Domain
& Frequency Bin
& Delay--Doppler (DD) Grid
\\

\hline
Time Domain Carrier
& Sinusoid (tone)
& Pulsone
\\

\hline
Bandwidth, $\bandwidth$ (sampling rate, $\sampRate$)
& $\fftSize\freqSpacing$
& $\numDelayBin\freqSpacing$
\\

\hline
Frame Duration, $\frameTime$
& $\numSymPerFrm/\freqSpacing$
& $\numDopplerBin/\freqSpacing$
\\

\hline
Waveform Block
& OFDM Symbol ($\fftSize$, 1D)
& OTFS Frame ($\numDelayBin\times\numDopplerBin$, 2D)
\\

\hline
\end{tabular}
    \vspace{-3mm}
\end{table*}
%% table ends

%%%%%%%%%%%%%%%%%%%%%%%%%%%%%%%%%%%%%%%%%%%%%%%%%%%%%%%%%%%%%%%%%%%%%%%%%%%%%%%%
%%%%%%%%%%%%%%%%%%%%%%%%%%%%%%%%%%%%%%%%%%%%%%%%%%%%%%%%%%%%%%%%%%%%%%%%%%%%%%%%
\section{Introduction}\label{sec:intro}

Orthogonal time frequency space (OTFS) modulation has been proposed as a promising waveform for high-mobility scenarios in next-generation (NextG) networks, including non-terrestrial satellite communications, unmanned aerial systems (UASs), and high-speed railways~\cite{wei2021orthogonal}.
In such environments, rapid mobility induces significant Doppler effects in wireless channels, particularly at higher carrier frequencies spanning the millimeter-wave (mmWave) and sub-terahertz (sub-THz) bands.
Conventional waveforms based on orthogonal frequency-division multiplexing (OFDM), widely adopted in 4G/5G systems, map data symbols onto orthogonal subcarriers in the frequency domain, effectively assuming channel decoupling across frequency bins.
This assumption degrades in the presence of significant Doppler spread. 
In contrast, OTFS modulation represents data symbols in the delay-Doppler (DD) domain, where doubly-spread channel dynamics are more naturally and explicitly captured, therefore enhancing robustness under high-mobility conditions~\cite{mehrotra2026design}.

However, the practical adoption of a new waveform depends on its achievable throughput, which in turn depends on its spectral efficiency and processing complexity.
While prior works primarily compared the spectral efficiency of OFDM and OTFS systems~\cite{khan2026does, mattu2026low}, their \emph{computational complexity} remains less studied from the real-time implementation perspective.
Virtualized radio access networks (vRAN), widely adopted in 5G systems, enable flexible, software-based implementations and have demonstrated strong support for OFDM~\cite{ding2020agora, qi2024savannah}, making them a natural platform to assess whether OTFS can achieve comparable processing latency.
vRAN systems typically rely on CPUs~\cite{ding2020agora}, while GPUs are increasingly adopted for computationally intensive tasks~\cite{qi2026decodex}.
To understand these computational requirements, it is essential to examine how different waveform structures translate into distinct channel models and processing patterns.

%%%%%%%%%%%%%%%%%%%%%%%%%%%%%%%%%%%%%%%%%%%%%%%%%%%%%%%%%%%%%%%%%%%%%%%%%%%%%%%%
\begin{figure}[!t]
    \centering
    \includegraphics[width=0.8\linewidth]{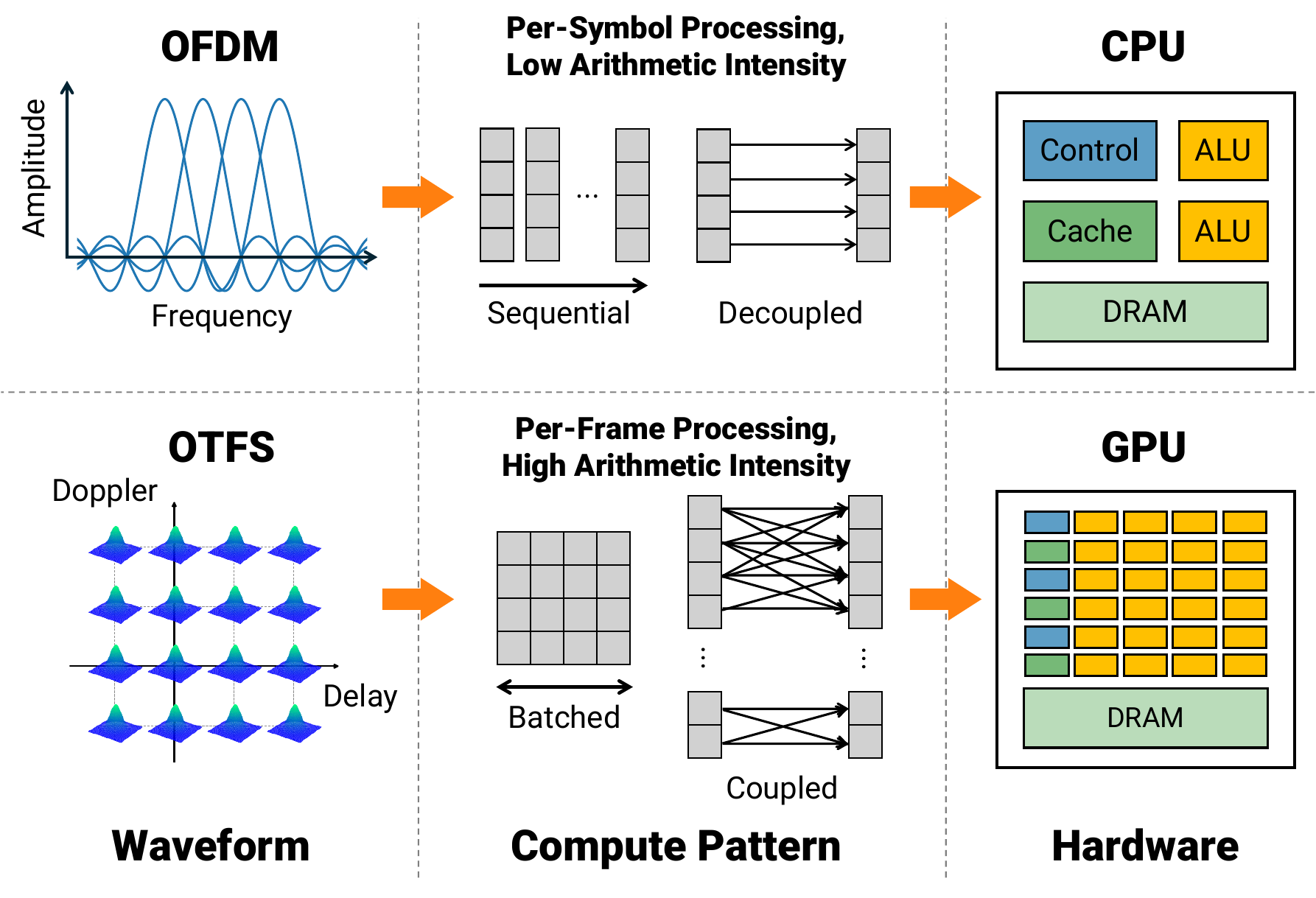}
    \caption{
    OFDM/OTFS processing supported by appropriate compute platforms.
    }
    \vspace{-3mm}
    \label{fig:overview}
\end{figure}
%%%%%%%%%%%%%%%%%%%%%%%%%%%%%%%%%%%%%%%%%%%%%%%%%%%%%%%%%%%%%%%%%%%%%%%%%%%%%%%%

%%
Fig.~\ref{fig:overview} shows how OFDM and OTFS signal processing patterns are matched to the appropriate vRAN compute platform.
OFDM assumes an approximately linear time-invariant (LTI) channel within each symbol duration, and modulates signals on the frequency-domain subcarriers.
However, OTFS explicitly accounts for the Doppler shift under a longer observation window, resulting in a linear time-variant (LTV) channel.
Compared to per-symbol one-dimensional processing in OFDM, OTFS operates on a two-dimensional symbol grid.

Another key challenge in practical real-time OTFS receiver digital signal processing (DSP) is its significantly higher computational complexity compared to OFDM.
While OFDM enables largely decoupled, per-subcarrier processing, OTFS operates over a DD grid with inherently coupled symbols, resulting in substantially increased arithmetic intensity.
As a result, GPU architectures with large-scale parallel computation emerge as a natural platform for OTFS baseband processing.

While prior works focus on the fundamentals and spectral efficiency of OTFS~\cite{wei2021orthogonal, mohammed2022otfs, khan2026does, mattu2026low}, \emph{this article takes a hardware-aware perspective and examines how waveform design directly shapes computational structure, complexity, and implementation-level latency}.
Specifically, we analyze the end-to-end OTFS receiver pipeline, characterize its computational pattern relative to OFDM, and match these characteristics with modern parallel computing platforms, such as GPUs.
We aim to provide new insights into the co-design of waveforms and compute architectures, and to assess the feasibility of real-time OTFS baseband processing for vRAN deployments.

%%%%%%%%%%%%%%%%%%%%%%%%%%%%%%%%%%%%%%%%%%%%%%%%%%%%%%%%%%%%%%%%%%%%%%%%%%%%%%%%
%%%%%%%%%%%%%%%%%%%%%%%%%%%%%%%%%%%%%%%%%%%%%%%%%%%%%%%%%%%%%%%%%%%%%%%%%%%%%%%%
\section{Aligning Time-Frequency Resources}
\label{sec:waveform}

We align the time-frequency resources of OFDM and OTFS waveforms to isolate and compare their computational characteristics.
Although OFDM and OTFS differ in their treatment of inter-carrier and inter-symbol interference (ICI/ISI)~\cite{khan2026does}, these aspects are beyond the scope of this work; we consider discrete Zak transform-based OTFS (Zak-OTFS)~\cite{mohammed2022otfs}.

Table~\ref{tab:ofdm_vs_otfs} compares the basic characteristics of OFDM and Zak-OTFS.
OFDM operates on frequency-domain symbols across $\fftSize$ subcarriers, where $\fftSize$ denotes the FFT size; the time-domain representation of such symbols corresponds to a superposition of sinusoids (tones).
In contrast, Zak-OTFS modulates signals on the DD-domain grid of size $\numDelayBin\times\numDopplerBin$, where $\numDelayBin$ and $\numDopplerBin$ denote the numbers of delay and Doppler bins, respectively.
A pulse in the DD domain corresponds to a pulse train modulated by a tone (a.k.a., a \emph{pulsone}) spanning both time and frequency~\cite{khan2026does}.
As a result, the basic waveform unit in OTFS spans an entire frame of size $\numDelayBin \times \numDopplerBin$, whereas in OFDM it corresponds to a single symbol of size $\fftSize$.

We align the input sampling rate $\sampRate$, subcarrier spacing $\freqSpacing$, and overall time--frequency occupancy of the two waveforms.
In OFDM, $\sampRate$, $\freqSpacing$, and the FFT size satisfy $\fftSize = \sampRate / \freqSpacing$, and the symbol duration is $\symDuration = 1 / \freqSpacing$, equivalent to $\fftSize$ time-domain samples.
For simplicity in complexity analysis, we assume no cyclic prefix (CP).
The occupied bandwidth $\bandwidth$ is assumed to be equal to $\sampRate$, and the frame duration $\frameTime$ is determined by $\symDuration$ and the number of symbols per frame, $\numSymPerFrm$.
In OTFS, the $\numDelayBin\times\numDopplerBin$ DD grid is defined over the same underlying time-frequency lattice as OFDM.
The delay resolution $\delayRes$ is determined by the signal bandwidth $\bandwidth$, yielding $\numDelayBin = \bandwidth / \freqSpacing$, while the Doppler resolution $\DopplerRes$ is determined by $\frameTime$, i.e., $\DopplerRes = 1 / \frameTime$.
We choose $\numDopplerBin$ in OTFS to match $\numSymPerFrm$ in OFDM, i.e., $\numDopplerBin = \numSymPerFrm$, so that $\frameTime$ is also aligned.
Consequently, an OTFS frame consists of $\numDelayBin \times \numDopplerBin$ symbols, spanning the entire time–frequency grid.

When $\numDelayBin=\fftSize$ and $\numDopplerBin=\numSymPerFrm$, OFDM and OTFS occupy the same time--frequency resource, with $\frameTime = \symDuration\numSymPerFrm = \fftSize\numSymPerFrm/\sampRate = \numDelayBin\numDopplerBin/\sampRate$ and bandwidth $\bandwidth=\sampRate$.
Without OTFS guard symbols or OFDM guard subcarriers, both systems provide the same nominal data resource capacity under this controlled setting.

\begin{figure*}[!t]
    \centering
    \includegraphics[width=\linewidth]{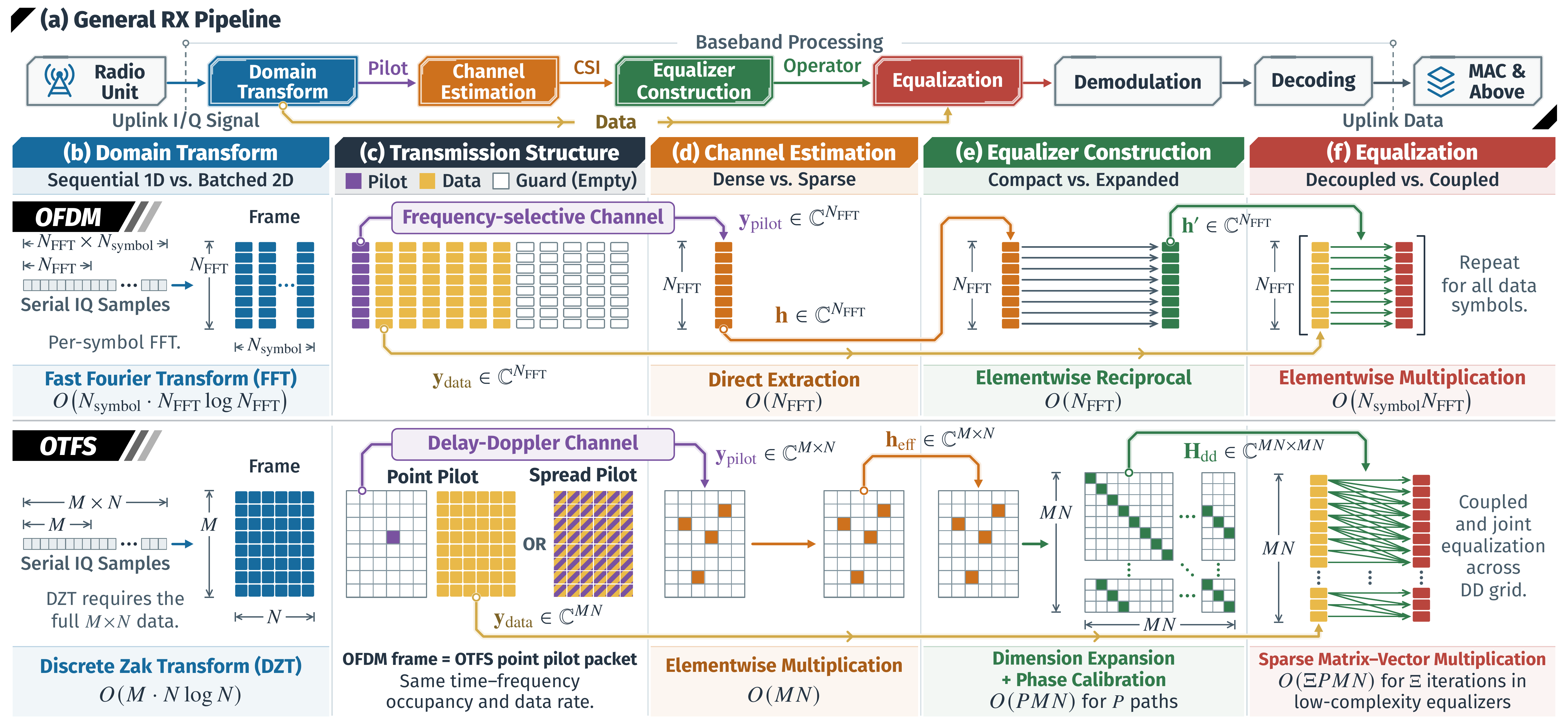}
    \caption{
    Typical receiver pipeline stages and the corresponding operation, operand dimensionality, and complexity of each stage in OFDM and OTFS processing.
    }
    \vspace{-3mm}
    \label{fig:pipeline}
\end{figure*}

%%%%%%%%%%%%%%%%%%%%%%%%%%%%%%%%%%%%%%%%%%%%%%%%%%%%%%%%%%%%%%%%%%%%%%%%%%%%%%%%
%%%%%%%%%%%%%%%%%%%%%%%%%%%%%%%%%%%%%%%%%%%%%%%%%%%%%%%%%%%%%%%%%%%%%%%%%%%%%%%%
\section{Receiver Processing Pipeline}
\label{sec:pipeline}

With aligned time--frequency resources, OTFS introduces fundamentally different computational challenges from OFDM.
While OFDM operates on compact, per-subcarrier channel representations that enable decoupled processing, OTFS models the channel over a delay–Doppler grid, leading to a larger system dimension and coupled processing across symbols.
This section focuses on how these structural differences translate into distinct receiver computation patterns.

%%%%%%%%%%%%%%%%%%%%%%%%%%%%%%%%%%%%%%%%%%%%%%%%%%%%%%%%%%%%%%%%%%%%%%%%%%%%%%%%
\subsection{Pipeline Overview}

Fig.~\ref{fig:pipeline}(a) depicts the general receiver pipeline with six stages that operate on pilot or data signals.
The periodic patterns of pilot and data signals reflect the transmission structure and shape the receiver's processing budget.
As demodulation and forward error correction (FEC) decoding are largely independent of the underlying waveform, the comparison between OFDM and OTFS focuses on the key processing stages (i.e., domain transformation, channel estimation, and equalization).

%%%%%%%%%%%%%%%%%%%%%%%%%%%%%%%%%%%%%%%%%%%%%%%%%%%%%%%%%%%%%%%%%%%%%%%%%%%%%%%%
\subsection{Domain Transform}
In Fig.~\ref{fig:pipeline}(b), OFDM uses the FFT to convert time-domain I/Q samples into the frequency domain.
For a frame of $\numSymPerFrm$ OFDM symbols, $\fftSize$-point FFTs for each symbol result in an overall complexity of $\bigO(\numSymPerFrm \cdot \fftSize \log \fftSize)$.
Each FFT can be performed independently when each symbol arrives.

Zak-OTFS uses the discrete Zak transform (DZT) to convert the I/Q samples into the DD domain, which operates on every $\numDelayBin \numDopplerBin$ samples and forms an $\numDelayBin \times \numDopplerBin$ grid.
DZT essentially performs FFTs along the $\numDopplerBin$ dimension to transform the signal into the Doppler domain, with additional phase shifts to account for the delay-dependent modulation across different time slots.
The complexity of DZT is thus $\bigO(\numDelayBin \cdot \numDopplerBin \log \numDopplerBin)$.

In contrast to the per-symbol FFT in OFDM, OTFS requires the entire frame (i.e., $\numDelayBin \numDopplerBin$ samples) to perform DZT.
This batching behavior extends to subsequent processing stages.

%%%%%%%%%%%%%%%%%%%%%%%%%%%%%%%%%%%%%%%%%%%%%%%%%%%%%%%%%%%%%%%%%%%%%%%%%%%%%%%%
\subsection{Transmission Structure}

The difference in symbol- and frame-level processing further reflects on pilot designs and transmission structures.

Although practical OFDM systems such as Wi-Fi and 5G NR~\cite{3gpp38.211} predominantly adopt comb-type or scattered pilot patterns for flexible and efficient resource allocation, we analyze block-type pilots, where each symbol is either pilot or data, to simplify the computational comparison.

OTFS supports point and spread pilots that trade off estimation accuracy and resource efficiency, illustrated in Fig.~\ref{fig:pipeline}(c).
Point pilot modulates a single pulse in the DD grid and observes the channel response across the $\numDelayBin \times \numDopplerBin$ grid, enabling straightforward, interference-free channel estimation.
With prior knowledge of the channel support, i.e., the maximum delay/Doppler spreads, the guard region around the point pilot can be determined accordingly, leaving the remaining DD grid for data~\cite{raviteja2019embedded}.
Spread pilots~\cite{ubadah2024zak} instead distribute the pilot energy across the DD grid through a spreading filter, and modulate both the pilot and the data into the same DD grid, improving allocation efficiency and reducing the peak-to-average power ratio (PAPR).
Channel estimation using either pilot design requires observing the entire $\numDelayBin \times \numDopplerBin$ grid due to the inherent coupling across delay and Doppler dimensions.

For simplicity, the OTFS point pilot is used to compare with OFDM, and the spread pilot latency is evaluated separately.
In Fig.~\ref{fig:pipeline}(c), an OTFS packet with one point pilot frame and one data frame, each defined over an $\numDelayBin \times \numDopplerBin$ grid, aligns the data throughput with an OFDM frame of one pilot symbol, $\numSymPerFrm$ data symbols, and $(\numSymPerFrm-1)$ guard symbols.
The spread pilot setup doubles the throughput on the same $\numDelayBin \times \numDopplerBin$ grid.

%%%%%%%%%%%%%%%%%%%%%%%%%%%%%%%%%%%%%%%%%%%%%%%%%%%%%%%%%%%%%%%%%%%%%%%%%%%%%%%%
\subsection{Channel Estimation}
In Fig.~\ref{fig:pipeline}(d), OFDM represents the channel as per-subcarrier frequency response.
As a result, the channel state information (CSI), $\mathbf{h}$, can be obtained by taking the FFT of the received pilot and dividing by the known pilot symbols, requiring only per-subcarrier processing in $\bigO(\fftSize)$.

In contrast, obtaining the DD domain channel $\chEffMat$ from an OTFS point pilot requires an element-wise phase compensation due to deterministic phase rotations, while a spread pilot requires a 2D cross-ambiguity across the DD grid.
This difference stems from the convolutional input–output relationship in the DD domain: a pulse directly reveals $\chEffMat$ whereas a full-grid transmission superimposes contributions from all grid locations.
Hence, the channel estimation complexity is $\bigO(\numDelayBin\numDopplerBin)$ for point pilots and $\bigO(\numDelayBin^2\numDopplerBin^2)$ for spread pilots.

%%%%%%%%%%%%%%%%%%%%%%%%%%%%%%%%%%%%%%%%%%%%%%%%%%%%%%%%%%%%%%%%%%%%%%%%%%%%%%%%

\begin{figure*}[!t]
    \centering
    \includegraphics[width=\linewidth]{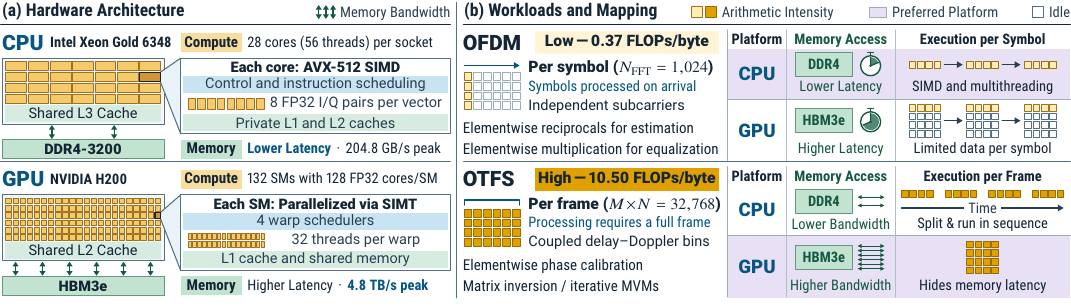}
    \caption{Matching OFDM and OTFS workloads to hardware.
    (a) CPUs offer lower memory latency, while GPUs offer more parallelism and memory bandwidth.
    (b) Low-intensity, per-symbol OFDM thus suits CPUs, while high-intensity, per-frame OTFS suits GPUs.
    Arrow counts and stopwatch sectors are illustrative.}
    \vspace{-3mm}
    \label{fig:proc_arch}
\end{figure*}

%%%%%%%%%%%%%%%%%%%%%%%%%%%%%%%%%%%%%%%%%%%%%%%%%%%%%%%%%%%%%%%%%%%%%%%%%%%%%%%%
\subsection{Equalizer Construction}

As shown in Fig.~\ref{fig:pipeline}(e), the OFDM channel representation is dense but decoupled across $\fftSize$ subcarriers, and per-subcarrier estimation preserves the dimensionality during equalizer construction.
Specifically, the scalar reciprocal for each subcarrier in $\mathbf{h}$ forms the equalization operator $\mathbf{h'}$, yielding a complexity of $\bigO(\fftSize)$ for a pilot symbol.
In contrast, the DD channel in OTFS is inherently sparse, but exhibits cross-dependence, i.e., each element in the DD grid may contribute to many other elements.
The coupled structure across the DD grid requires joint processing and expands the dimension from the $\numDelayBin \times \numDopplerBin$ channel response $\chEffMat$ to a $\numDelayBin\numDopplerBin \times \numDelayBin\numDopplerBin$ non-diagonal operator $\chMatDD$ for equalization.

Conventional equalizers for OTFS, such as linear minimum mean square error (LMMSE)~\cite{mattu2026low}, involve solving this large-dimension $\chMatDD$ with a complexity of $\bigO(\numDelayBin^3\numDopplerBin^3)$.
Although low-complexity equalizers~\cite{mattu2026low, thaj2020mrc} with structured sparsity~\cite{zheng2026real} reduce the complexity for $\chMatDD$ construction to $\bigO(\numPath \numDelayBin \numDopplerBin)$, where $\numPath$ is the number of paths in the channel, the required operation is still more than that of OFDM.

%%%%%%%%%%%%%%%%%%%%%%%%%%%%%%%%%%%%%%%%%%%%%%%%%%%%%%%%%%%%%%%%%%%%%%%%%%%%%%%%
\subsection{Equalization}

In OFDM, equalization involves element-wise complex scaling across subcarriers for all data symbols.
The entire process requires $\bigO(\numSymPerFrm \fftSize)$ scalar multiplications for an OFDM frame, reflecting a fully decoupled per-subcarrier per-symbol processing structure.

As illustrated in Fig.~\ref{fig:pipeline}(f), OTFS equalization operates on a coupled DD-domain representation.
Conventional LMMSE equalization using a dense $\chMatDD$ has a complexity of $\bigO(\numDelayBin^2\numDopplerBin^2)$.
By exploiting the sparsity of the DD channel, this complexity can be reduced to $\bigO(\cgaIters \numPath \numDelayBin \numDopplerBin)$ for $\cgaIters$ iterations using low-complexity equalizers~\cite{thaj2020mrc, mattu2026low}.
Specifically, the sparsity-aware equalization~\cite{zheng2026real} performs $\numDelayBin\numDopplerBin$ parallelizable inner products, each with length $\numPath$, for each iteration.
Similar to the transform stage, OTFS requires the entire $\numDelayBin \times \numDopplerBin$ data grid to be available for equalization, whereas OFDM allows symbol-level processing due to its decoupled structure.

%%%%%%%%%%%%%%%%%%%%%%%%%%%%%%%%%%%%%%%%%%%%%%%%%%%%%%%%%%%%%%%%%%%%%%%%%%%%%%%%
%%%%%%%%%%%%%%%%%%%%%%%%%%%%%%%%%%%%%%%%%%%%%%%%%%%%%%%%%%%%%%%%%%%%%%%%%%%%%%%%
\section{Matching Compute with Hardware}

Building on the identified computation patterns, this section maps OFDM and OTFS processing to hardware architectures.

%%%%%%%%%%%%%%%%%%%%%%%%%%%%%%%%%%%%%%%%%%%%%%%%%%%%%%%%%%%%%%%%%%%%%%%%%%%%%%%%

\begin{figure*}[!t]
    \centering
    \subfloat[Arithmetic Operations for DSP Stages and OFDM/OTFS Operation Regions]{
    \includegraphics[width=0.7\linewidth]{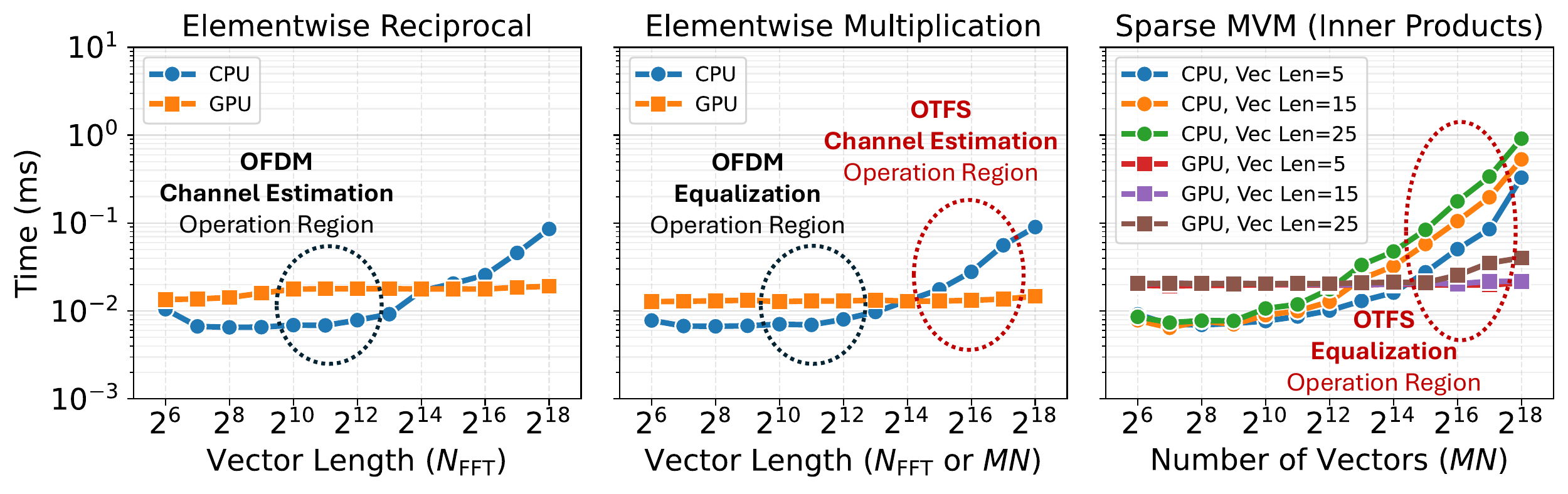}
    \label{subfig:time_unit_test}}
    \subfloat[End-to-end Pipeline]{
    \includegraphics[width=0.27\linewidth]{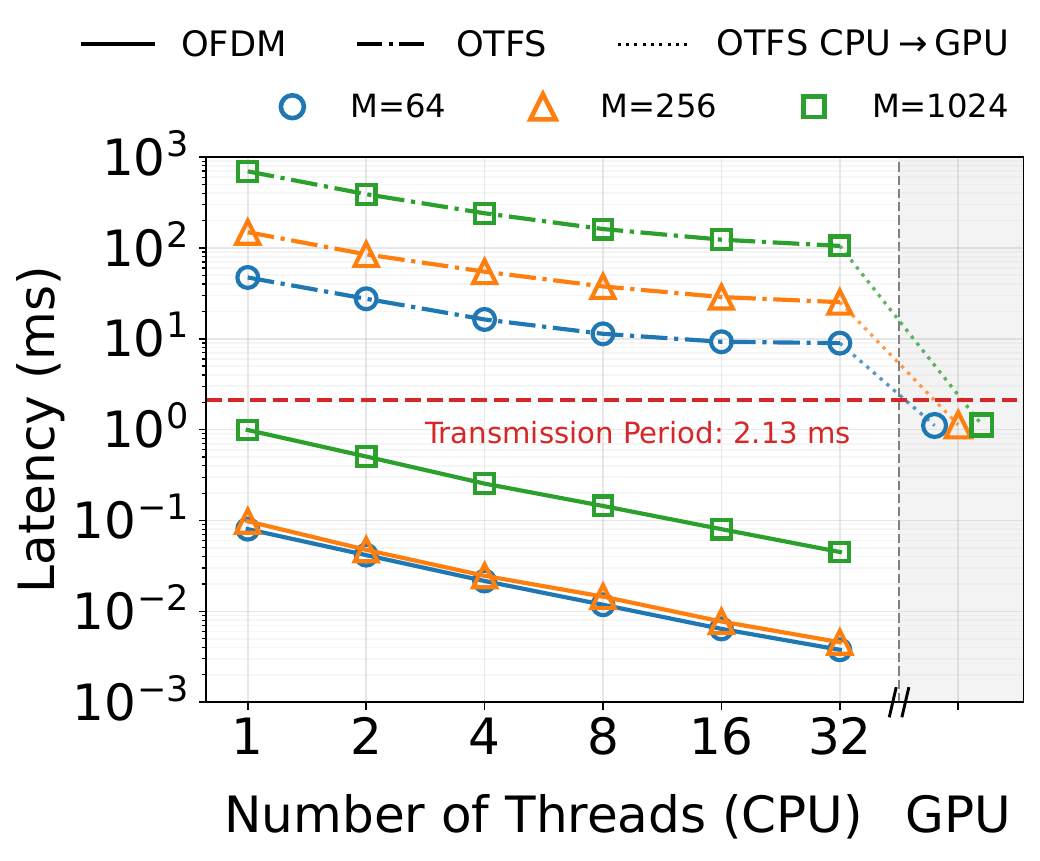}
    \label{subfig:time_e2e}}
    \caption{
    Mean CPU and GPU processing latency for OFDM and OTFS signals.
    (a) The operation regions correspond to aligned OFDM and OTFS signal dimensions $\fftSize=\numDelayBin=\{1024,2048,4096\}$ and $\numSymPerFrm=\numDopplerBin=32$.
    GPU achieves lower latency in the OTFS regions.
    (b) The GPU advantage translates to the end-to-end pipeline, enabling real-time OTFS baseband processing where 32-thread CPU execution exceeds the deadline.}
    \label{fig:latency}
    \vspace{-3mm}
\end{figure*}

%%%%%
%%%%%
\subsection{Hardware Characteristics of CPU and GPU }

CPUs remain the default compute platform in vRAN systems due to their programmability and mature software ecosystem.
Prior work has shown that multi-core CPU servers can efficiently support OFDM signal processing for 5G~\cite{ding2020agora, qi2024savannah}.
Modern CPUs are designed for low-latency execution across diverse workloads, featuring deep memory hierarchies and optimized control logic for fast and flexible instruction scheduling.
From a parallel computing perspective, CPUs primarily exploit moderate parallelism through a combination of intra-core single-instruction multiple-data (SIMD) vectorization~\cite{qi2024savannah} and inter-core multi-threading~\cite{ding2020agora}.
Each core operates on short vectors per instruction, with overall parallelism scaling with the number of cores.
For example, an Intel Xeon Gold 6348 CPU supports 56 threads, each processing 8 complex-valued data elements per AVX-512 instruction~\cite{qi2024savannah}.
However, the aggregate parallelism and throughput of CPUs remain limited compared to throughput-oriented architectures, constraining performance for large-scale, highly parallel workloads.

In contrast, GPUs have emerged as a compelling alternative with the advancement of general-purpose GPU (GPGPU), enabling efficient execution of large-scale data-parallel operations, e.g., matrix arithmetic.
GPUs are designed for high-throughput execution, consisting of many streaming multi-processors (SMs) operating under a single-instruction multiple-thread (SIMT) model, enabling orders-of-magnitude higher parallelism than CPUs.
The key distinction between CPUs and GPUs lies in the trade-off between memory latency and parallelism (Fig.~\ref{fig:proc_arch}(a)):
GPUs typically incur higher memory access latency but offer significantly higher memory bandwidth and compute resources.
Efficient GPU execution, therefore, requires workloads with sufficient parallelism and high arithmetic intensity.
For example, NVIDIA H200 features on the order of 10k compute cores across over 100 SMs with multi-TB/s memory bandwidth, whereas server-class CPUs offer an order-of-magnitude lower bandwidth around {200}\thinspace{GB/s}.

In current vRAN systems, GPUs are increasingly used to accelerate computationally intensive tasks such as multiple-input multiple-output (MIMO) processing~\cite{villa2025x5g} and FEC decoding~\cite{qi2026decodex}.
GPU-based testbeds, including those running NVIDIA Aerial~\cite{villa2025x5g}, have demonstrated support for multi-cell deployments, high-order MIMO, and AI/ML workload within the RAN.
These developments highlight the growing role of GPUs in handling compute-intensive baseband processing and motivate their use for emerging waveforms such as OTFS.

%%%%%%%%%%%%%%%%%%%%%%%%%%%%%%%%%%%%%%%%%%%%%%%%%%%%%%%%%%%%%%%%%%%%%%%%%%%%%%%%
\subsection{Computation Patterns of OFDM and OTFS}

Fig.~\ref{fig:proc_arch}(b) summarizes the computation patterns of OFDM and OTFS processing from Fig.~\ref{fig:pipeline}.
OFDM channel estimation and equalization primarily consist of element-wise reciprocals and multiplications, i.e., one scalar operation per subcarrier per stage, resulting in low arithmetic intensity.
For example, for an OFDM receiver operating on complex floating-point numbers (8 bytes per I/Q sample) and $\fftSize=1{,}024$, each frame consists of one pilot symbol and $\numSymPerFrm=32$ data symbols, yielding a total data movement of 540{,}672 bytes.
Each pilot subcarrier requires one complex reciprocal (5 floating-point operations, or FLOPs), while each data subcarrier requires one complex multiplication (6 FLOPs).
A total of 201{,}728 FLOPs per frame yields an arithmetic intensity of {0.37}\thinspace{FLOPs/byte}.

In contrast, OTFS equalization involves high-arithmetic-intensity operations, such as matrix inversion or iterative matrix-vector multiplication (MVM).
Consider a sparsity-aware OTFS receiver with $\numDelayBin=1024$, $\numDopplerBin=32$, and $\numPath=5$.
Each pilot and data frame contains $\numDelayBin\numDopplerBin=32{,}768$ elements, corresponding to a data movement of 1,048,576 bytes.
Channel estimation with point pilot requires $\numDelayBin\numDopplerBin$ phase calibrations, constructing $\chMatDD$ is in $\bigO(\numPath\numDelayBin\numDopplerBin)$, and iterative equalization is in $\bigO(\cgaIters\numPath\numDelayBin\numDopplerBin)$.
Assuming $\cgaIters=10$ iterations in conjugate gradient equalizer~\cite{zheng2026real, mattu2026low}, the pipeline contains approximately 11{,}010{,}048 FLOPs and an overall arithmetic intensity of {10.50}\thinspace{FLOPs/byte}, i.e., 28.14$\times$ that of OFDM.

%%%%%%%%%%%%%%%%%%%%%%%%%%%%%%%%%%%%%%%%%%%%%%%%%%%%%%%%%%%%%%%%%%%%%%%%%%%%%%%%
\subsection{Matching Computation to Hardware}

Fig.~\ref{fig:proc_arch}(b) further maps OFDM and OTFS processing workloads onto CPU and GPU platforms.
Arithmetic intensity is indicated by color shading (darker for higher intensity), while memory latency and bandwidth are represented by stopwatch sectors and the number of arrows between memory and compute units, respectively.
When processing OFDM signals on modern CPUs, parallelizing subcarrier-level operations across threads~\cite{ding2020agora} or SIMD vector lanes~\cite{qi2024savannah} is sufficient, since each OFDM symbol contains $\fftSize$ independent subcarriers (e.g., $\fftSize=1024$).
In this scenario, the OFDM processing benefits from the low-latency memory and aligns well with CPU architectures for real-time execution.

However, OTFS workloads involve extended channel matrices and coupled equalization across the DD grid, making efficient parallelization on CPUs more challenging.
As discussed in the previous section, processing each OTFS frame involves on the order of $\numDelayBin\numDopplerBin$ (e.g., $\numDelayBin\numDopplerBin=32{,}768$) interacting computations.
While CPUs can exploit both multi-threading and SIMD vectorization, the available parallelism remains limited compared to the problem size.
Consequently, execution proceeds in multiple sequential batches, with only a subset of computations processed concurrently, which increases latency.

In contrast, GPUs provide massive parallelism through thousands of concurrent threads distributed across SMs.
The higher memory access latency in GPUs can be hidden and amortized for OTFS workloads due to their natural batching and high arithmetic intensity, enabling efficient use of high-bandwidth memory and making GPUs a natural fit for OTFS.

\begin{figure*}[!t]
    \centering
    \subfloat[OFDM vs. Point-pilot OTFS Stages]{
    \includegraphics[width=0.24\linewidth]{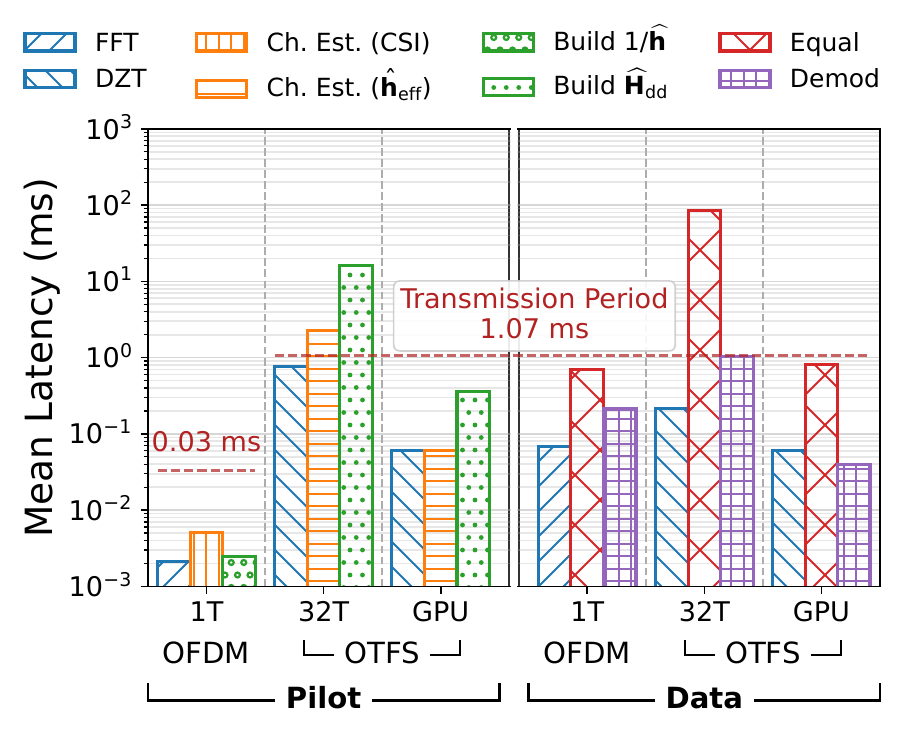}
    \label{subfig:time_breakdown}}
    \subfloat[Point vs. Spread Pilot OTFS]{
    \includegraphics[width=0.24\linewidth]{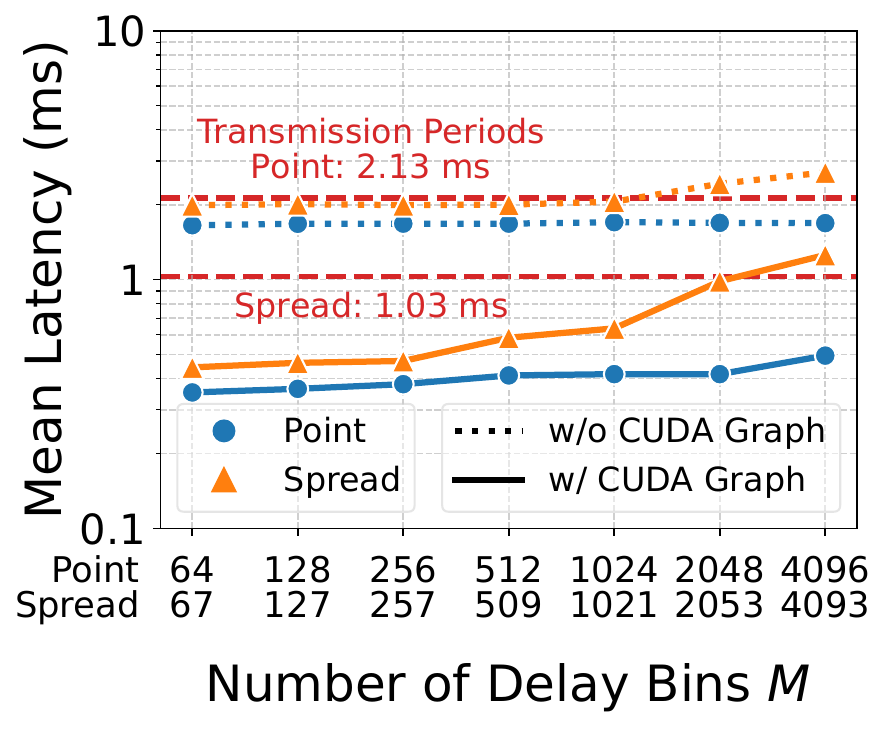}
    \label{subfig:time_pilot_struct}}
    \subfloat[Scalability of MIMO Equalization]{
    \includegraphics[width=0.24\linewidth]{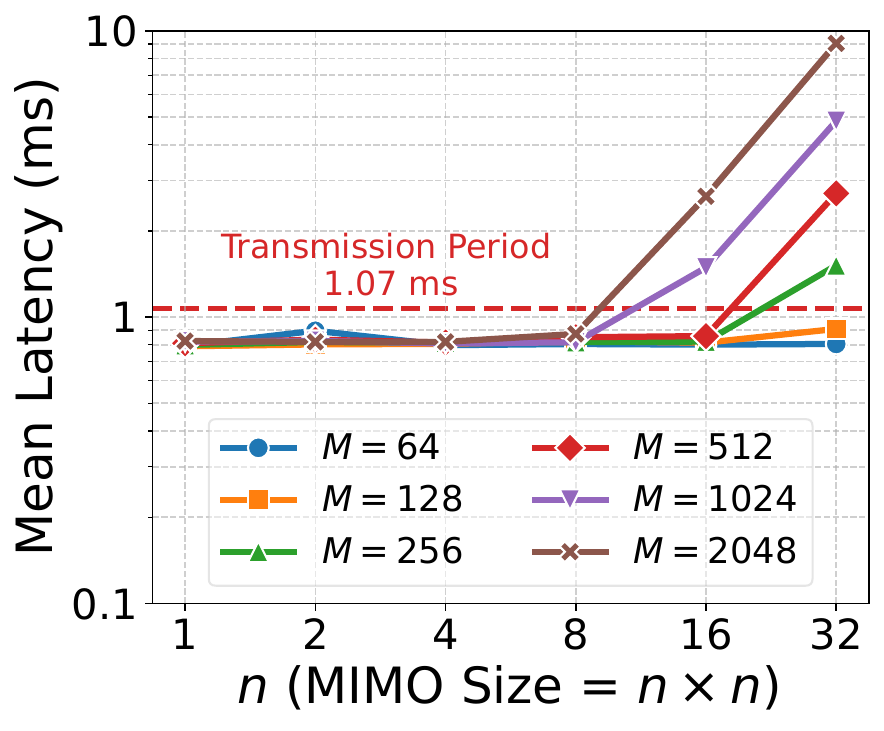}
    \label{subfig:time_mimo_kernel}}
    \subfloat[Cross-GPU Validation]{
    \includegraphics[width=0.24\linewidth]{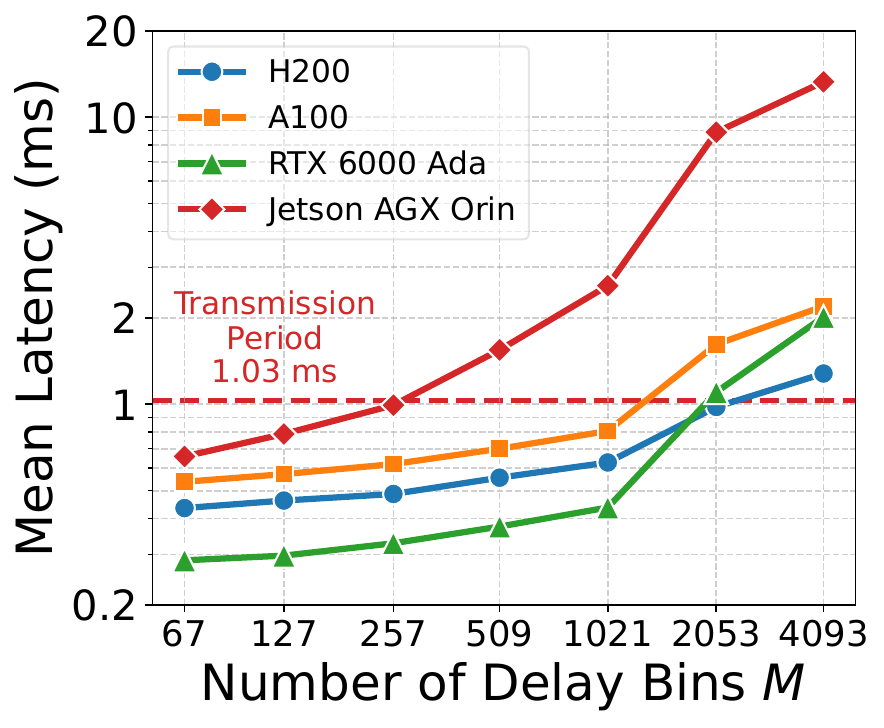}
    \label{subfig:time_gpu_models}}
    \caption{
    Latency analysis of practical OTFS processing.
    (a) OFDM/OTFS pipeline breakdown across CPU thread counts (T) and GPU execution, showing higher latency of OTFS stages.
    (b) OTFS end-to-end latency with point and spread pilots on GPU, where CUDA Graph enables spread pilot processing to meet the deadline.
    (c) OTFS equalization latency across MIMO dimensions. GPU shows potential to support up to 8$\times$8 MIMO for $\numDelayBin=2048$.
    (d) OTFS end-to-end latency with spread pilot on multiple GPU models, showing a consistent trend with RTX 6000 Ada achieving the lowest latency for $\numDelayBin\leq1021$.
    }
    \label{fig:detail_perf}
    \vspace{-3mm}
\end{figure*}

%%%%%%%%%%%%%%%%%%%%%%%%%%%%%%%%%%%%%%%%%%%%%%%%%%%%%%%%%%%%%%%%%%%%%%%%%%%%%%%%
%%%%%%%%%%%%%%%%%%%%%%%%%%%%%%%%%%%%%%%%%%%%%%%%%%%%%%%%%%%%%%%%%%%%%%%%%%%%%%%%
\section{Cross-Platform Latency Analysis}\label{sec:perf}

This section provides latency analysis for both unit arithmetic operations and the end-to-end DSP pipeline.
The evaluation is performed on an Intel Xeon Gold 6348 CPU and an NVIDIA H200 GPU unless otherwise specified.
Additional GPU models, including NVIDIA A100, RTX 6000 Ada, and Jetson AGX Orin, are evaluated in Sec.~\ref{subsec:cross_gpu}.

%%%%%%%%%%%%%%%%%%%%%%%%%%%%%%%%%%%%%%%%%%%%%%%%%%%%%%%%%%%%%%%%%%%%%%%%%%%%%%%%
\subsection{Benchmarking Scalability of Arithmetic Operations}
In OFDM, channel estimation and equalization are performed through element-wise reciprocals and multiplications, respectively, whereas OTFS involves element-wise multiplication followed by iterative MVM.
To translate the previously analyzed DSP complexity into latency, we benchmark the scalability of these arithmetic primitives on CPU and GPU.
Fig.~\ref{fig:latency}\subref{subfig:time_unit_test} presents the mean processing latency of element-wise reciprocal, element-wise multiplication, and sparse MVM over the input size, all under complex floating-point numbers.
We consider multi-threading on CPU and SIMT on GPU.
For each vector element, the reciprocal divides one by the input scalar, and the multiplication produces the product of the two input scalars.
Sparse MVM consists of multiple inner products with varying vector lengths, implemented using discontiguous memory to reflect the OTFS channel structure~\cite{zheng2026real}.

As shown in Fig.~\ref{fig:latency}\subref{subfig:time_unit_test}, GPUs exhibit nearly constant latency for element-wise operations, whereas CPU latency increases with input size.
As a result, CPUs are more efficient for small problem sizes, while GPUs become advantageous beyond a crossover point around 16,384.
Since OFDM processing involves element-wise operations at moderate sizes (e.g., $\fftSize \leq 4{,}096$), it favors CPU execution, whereas OTFS channel estimation, requiring $\numDelayBin\numDopplerBin$ operations (e.g., $\numDelayBin\numDopplerBin\geq32{,}768$), naturally falls into the GPU-efficient regime.
Given the structured sparsity in the DD channel~\cite{zheng2026real}, the MVM in OTFS iterative equalizer requires $\numDelayBin\numDopplerBin$ inner products, each with the vector length $\numPath$, with $\numPath \ll \numDelayBin\numDopplerBin$.
Fig.~\ref{fig:latency}\subref{subfig:time_unit_test} shows that sparse MVM benefits from GPU across vector length $\numPath$.

%%%%%%%%%%%%%%%%%%%%%%%%%%%%%%%%%%%%%%%%%%%%%%%%%%%%%%%%%%%%%%%%%%%%%%%%%%%%%%%%
\subsection{End-to-End Processing Latency Comparison}

Following the resource alignment discussed earlier, we set $(\fftSize, \numSymPerFrm) = (\numDelayBin, \numDopplerBin)$, zero OFDM CP, and no OTFS data guard.
We evaluate two open-source baseband processing frameworks for OFDM~\cite{qi2024savannah} and OTFS~\cite{zheng2026real}, respectively.
Savannah~\cite{qi2024savannah} implements efficient OFDM processing using multi-threading with POSIX threads and SIMD vectorization;
the OTFS framework~\cite{zheng2026real} supports both CPU and GPU execution with sparsity-aware processing, employing OpenMP for multi-threaded CPU implementation and PyTorch for GPU acceleration.
Since Savannah~\cite{qi2024savannah} employs an LMMSE equalizer and the OTFS framework~\cite{zheng2026real} fixes the number of iterations in equalization, the processing latency is independent of the transmission quality, i.e., the signal-to-noise ratio (SNR).

We use the transmission period as the real-time latency constraint, since finishing the end-to-end processing within this period avoids backlog accumulation.
This end-to-end processing includes domain transform, channel estimation, equalizer construction, equalization, and demodulation.
Fig.~\ref{fig:latency}\subref{subfig:time_e2e} shows this end-to-end processing latency across the number of CPU threads and GPU, with $\numDelayBin=\fftSize=\{64, 256, 1024\}$.
We consider an OFDM frame with one pilot symbol, $\numSymPerFrm=32$ data symbols, and 31 guard symbols; an OTFS packet has one pilot frame and one data frame with $\numDopplerBin=32$.
Both an OFDM frame and an OTFS packet have the transmission period of {2.13}\thinspace{\msec} for a subcarrier spacing of {30}\thinspace{kHz}.

Even with $\fftSize = 1024$, OFDM processing scales well with the number of threads, and meets real-time constraints even with a single CPU thread.
In contrast, for OTFS with $\numDelayBin = 64$, the processing latency using 32 CPU threads remains around four times larger than the transmission period.
Consistent with our hardware affinity analysis, OFDM scales effectively across CPU threads by partitioning computation across symbols and subcarriers, whereas OTFS exhibits diminishing CPU scaling.
Offloading the OTFS processing pipeline to a GPU brings the latency within the real-time constraint.
Note that GPU processing latency is largely insensitive to $\numDelayBin$, as it is dominated by constant kernel-launch overhead~\cite{zheng2026real},
indicating that GPU acceleration is most effective when the problem size is sufficiently large.
Our latency analysis focuses on baseband DSP and does not include system-level vRAN overheads such as fronthaul I/Q transport, buffering, host--device data transfer, scheduling, and multi-user resource sharing.
Therefore, the reported results characterize the feasibility of the real-time baseband processing and should not be interpreted as the latency of a complete vRAN system.

To further identify the sources of the end-to-end processing latency,
Fig.~\ref{fig:detail_perf}\subref{subfig:time_breakdown} shows the latency breakdown across receiver DSP stages, separately reporting pilot and data processing times for $\numDelayBin = \fftSize = 1024$.
The 32 OFDM data symbols and one OTFS data frame are transmitted over a duration of $32 \cdot \symDuration = 1.07$\thinspace{\msec}.
CPU measurements are reported for single-thread (1T) and 32-thread (32T) configurations for OFDM and OTFS, respectively.
While OFDM on a single CPU core (1T) runs in real-time, for OTFS on a CPU with 32 threads, channel estimation, equalizer construction, and equalization exceed the deadline by up to orders of magnitude, although DZT scales effectively with more threads.
On GPUs, these stages benefit from massive parallelism and more effective exploitation of sparsity-aware computation.
Specifically, the latency of constructing $\chMatDD$ reduces from {16.33}\thinspace{\msec} on 32-T CPU to {0.36}\thinspace{\msec} on GPU (45.37$\times$), and that of equalization from {84.45}\thinspace{\msec} to {0.81}\thinspace{\msec} (104.21$\times$).

In summary, the batched execution and coupled channel model of OTFS limit CPU scalability, while channel sparsity and GPU parallelism enable real-time baseband processing.

%%%%%%%%%%%%%%%%%%%%%%%%%%%%%%%%%%%%%%%%%%%%%%%%%%%%%%%%%%%%%%%%%%%%%%%%%%%%%%%%
\subsection{Sensitivity Analysis for Practical Waveform Configuration}

We examine the impact of practical CP, guard, and pilot overheads on effective throughput and processing deadlines.
For CP-OFDM with 30\thinspace{kHz} subcarrier spacing, a representative 72-sample CP (2.34\thinspace{\usec}) at 30.72\thinspace{MSps} incurs a 6.57\% resource overhead and extends the transmission period by 7.03\%, without changing the dominant processing dimension.
Increased Doppler spread may require denser pilots due to reduced coherence time~\cite{khan2026does}.
For Zak-OTFS, our point-pilot configuration allocates 50\% of the packet resources for pilot with a 2.13 ms processing deadline.
Alternatively, an embedded point pilot requires a channel-dependent guard region, e.g., a maximum excess delay of 2.34~$\mu$s corresponds to 72 delay bins and a 14.36\% pilot/guard overhead for $M=1024$~\cite{khan2026does}.
Superimposed spread pilots~\cite{ubadah2024zak} eliminate reserved DD-domain guard regions, with a tighter processing deadline of 1.03 ms, as evaluated in the next section.
These overheads affect resource efficiency and timing budgets without changing the fundamental computational characteristics of the two waveforms.

%%%%%%%%%%%%%%%%%%%%%%%%%%%%%%%%%%%%%%%%%%%%%%%%%%%%%%%%%%%%%%%%%%%%%%%%%%%%%%%%
%%%%%%%%%%%%%%%%%%%%%%%%%%%%%%%%%%%%%%%%%%%%%%%%%%%%%%%%%%%%%%%%%%%%%%%%%%%%%%%%
\section{Toward Practical OTFS Processing on GPUs}
\label{sec:extension}

This section explores more practical OTFS pilot structures, equalizer scalability for MIMO, and cross-GPU validation.

%%%%%%%%%%%%%%%%%%%%%%%%%%%%%%%%%%%%%%%%%%%%%%%%%%%%%%%%%%%%%%%%%%%%%%%%%%%%%%%%
\subsection{OTFS Spread Pilots and CUDA Graph on GPU}

We extend the point-pilot-based processing framework~\cite{zheng2026real} to support spread pilots~\cite{ubadah2024zak}, which require all DSP stages be performed within a tighter frame-level latency budget.
Fig.~\ref{fig:detail_perf}\subref{subfig:time_pilot_struct} compares the end-to-end GPU latency of OTFS processing using point and spread pilots.
For the adopted spread pilot construction, $\numDelayBin$ and $\numDopplerBin$ are chosen as odd primes: we select $\numDelayBin$ as the closest prime to each point-pilot setting and set $\numDopplerBin=31$, yielding a transmission period of {1.03}\thinspace{\msec}.
While the spread-pilot processing incurs higher latency than point-pilot and initially exceeds its tighter deadline, the CUDA Graph reduces kernel-launch overhead, enabling spread-pilot OTFS to meet the deadline up to $\numDelayBin=2053$.

%%%%%%%%%%%%%%%%%%%%%%%%%%%%%%%%%%%%%%%%%%%%%%%%%%%%%%%%%%%%%%%%%%%%%%%%%%%%%%%%
\subsection{Equalizing MIMO Channel}

Similar to OFDM, MIMO--OTFS has been studied for spatial parallelism~\cite{ramachandran2018mimo}.
However, the channel matrix further grows into $\numRxAnt\numDelayBin\numDopplerBin\times\numTxAnt\numDelayBin\numDopplerBin$, where $\numRxAnt$ and $\numTxAnt$ are RX and TX antenna counts, respectively.
Given the high equalization complexity discussed earlier and the latency bottleneck observed in Fig.~\ref{fig:detail_perf}\subref{subfig:time_breakdown}, we implement a low-complexity, sparsity-aware MIMO equalizer inspired by the SISO version~\cite{mattu2026low} in the open-source framework~\cite{zheng2026real}.
Accordingly, this MIMO equalizer has the complexity of $\bigO(\cgaIters \numRxAnt\numTxAnt \numPath \numDelayBin \numDopplerBin)$.
Fig.~\ref{fig:detail_perf}\subref{subfig:time_mimo_kernel} profiles the latency of such MIMO equalizer kernel on H200 GPU for $\cgaIters=10$, $\numPath=6$, and $\numDopplerBin=32$ across $\numDelayBin$ and $n$, where $n=\numRxAnt=\numTxAnt$.
For $\numDelayBin=2048$, the equalization latency remains within the transmission period up to 8$\times$8 MIMO.

%%%%%%%%%%%%%%%%%%%%%%%%%%%%%%%%%%%%%%%%%%%%%%%%%%%%%%%%%%%%%%%%%%%%%%%%%%%%%%%%
\subsection{Performance across GPU Models}\label{subsec:cross_gpu}

While the previous GPU results use an H200 GPU (data-center), Fig.~\ref{fig:detail_perf}\subref{subfig:time_gpu_models} further evaluates the OTFS spread pilot pipeline with CUDA Graph on A100 (data-center), RTX 6000 Ada (workstation), and Jetson AGX Orin (edge) platforms with a deadline associated with $\numDopplerBin=31$, showing that higher-end GPUs do not necessarily yield lower latency.
Notably, even Jetson AGX Orin meets the real-time deadline up to $\numDelayBin=257$ with spread pilots, whereas Fig.~\ref{fig:latency}\subref{subfig:time_e2e} shows that the 32-thread CPU exceeds the deadline at $\numDelayBin=64$ with point pilots.

%%%%%%%%%%%%%%%%%%%%%%%%%%%%%%%%%%%%%%%%%%%%%%%%%%%%%%%%%%%%%%%%%%%%%%%%%%%%%%%%
%%%%%%%%%%%%%%%%%%%%%%%%%%%%%%%%%%%%%%%%%%%%%%%%%%%%%%%%%%%%%%%%%%%%%%%%%%%%%%%%
\section{Open Challenges and Future Works}\label{sec:future}

%%%%%%%%%%%%%%%%%%%%%%%%%%%%%%%%%%%%%%%%%%%%%%%%%%%%%%%%%%%%%%%%%%%%%%%%%%%%%%%%
\subsection{Full Pipeline MIMO--OTFS}
Although we preliminarily explore the feasibility of MIMO--OTFS through its equalization stage, a full receiver pipeline with MIMO channel estimation, equalizer construction, and further GPU optimization remains unexplored.
Moreover, MIMO links may share delay--Doppler structures and exhibit spatial correlations due to the common physical propagation environment.
Incorporating such more realistic MIMO channel models and designing a receiver that exploits these structures remain interesting directions of future work.

%%%%%%%%%%%%%%%%%%%%%%%%%%%%%%%%%%%%%%%%%%%%%%%%%%%%%%%%%%%%%%%%%%%%%%%%%%%%%%%%
\subsection{Integrated Sensing and Communication (ISAC)}
The large DD grid in OTFS increases computational complexity, but also provides finer DD resolution.
With sufficient bandwidth, the OTFS receiver can directly resolve the channel response as a structured representation of the propagation environment, explicitly capturing multipath components.
This makes OTFS particularly attractive for ISAC applications.

Furthermore, learning-based applications that exploit DD channel representations are emerging.
In such settings, executing the OTFS processing pipeline on GPU platforms is well aligned with both the high computational demand and the data-parallel nature of downstream machine learning workloads.

%%%%%%%%%%%%%%%%%%%%%%%%%%%%%%%%%%%%%%%%%%%%%%%%%%%%%%%%%%%%%%%%%%%%%%%%%%%%%%%%
\subsection{Testbed Integration of OTFS}

While the previous subsections focus on the algorithmic and computational aspects of OTFS processing, its integration into practical testbeds remains an important next step.
Existing vRAN and Open-RAN (O-RAN) testbeds have largely been developed around OFDM, with increasing support for GPU-accelerated features~\cite{villa2025x5g}.
In contrast, OTFS evaluations have primarily been limited to simulations~\cite{zheng2026real} or on CPU~\cite{mattu2026low}.
Given the computation patterns identified in this work, integrating OTFS into existing testbeds, particularly with heterogeneous CPU–GPU platforms, presents an interesting direction for validating system-level real-time feasibility.

%%%%%%%%%%%%%%%%%%%%%%%%%%%%%%%%%%%%%%%%%%%%%%%%%%%%%%%%%%%%%%%%%%%%%%%%%%%%%%%%
%%%%%%%%%%%%%%%%%%%%%%%%%%%%%%%%%%%%%%%%%%%%%%%%%%%%%%%%%%%%%%%%%%%%%%%%%%%%%%%%
\section{Conclusion}\label{sec:concl}

OTFS emerges as a promising new waveform for 6G by embracing a doubly-spread channel model.
Despite its robustness in high-Doppler scenarios, the OTFS receiver pipeline induces unique compute patterns, including high arithmetic intensity, batched processing, and coupled input--output relationships, compared with conventional OFDM.
GPUs provide massive parallelism and high memory bandwidth that align well with these compute patterns.
Our evaluations show that GPU acceleration enables real-time OTFS baseband processing across point and spread pilot configurations, while preliminary MIMO and cross-GPU results demonstrate its scalability.

%

%%
% \begin{acks}
% Acks
% \end{acks}

%%
\bibliographystyle{IEEEtran}
\bibliography{reference}

\end{document}